# SR Data Extraction Plugin: A Browser-Based Tool for AI-Assisted Data Extraction with Source Highlighting and Human Verification in Systematic Reviews

**Authors:**

Yuki Kataoka [1,2,3,4,5,6], Ryuhei So [3,7], Jun Watanabe [3,8,9], Kentaro Ishida [3,10], Masahiro Banno [3,11], Tomohiro Takayama [3,12], Yasushi Tsujimoto [3,13,14,15], Tomoo Sato [3,16], Eisuke Dohi [17], Toshi A. Furukawa [18]

**Affiliations:**

[1] Center for Postgraduate Clinical Training and Career Development, Nagoya University Hospital, 65, Tsurumai-cho, Showa-ku, Nagoya-city, Aichi, Japan [2] Center for Medical Education, Graduate School of Medicine, Nagoya University, 65, Tsurumai-cho, Showa-ku, Nagoya-city, Aichi, Japan [3] Scientific Research WorkS Peer Support Group (SRWS-PSG), Osaka, Japan [4] Department of Healthcare Epidemiology, Graduate School of Medicine, Kyoto University, Yoshida Konoe-cho, Sakyo-ku, Kyoto 606-8501, Japan [5] Department of International and Community Oral Health, Tohoku University Graduate School of Dentistry, 4-1, Seiryo-machi, Aoba-ku, Sendai, Miyagi, 980-8575, Japan [6] Department of Internal Medicine, Kyoto Min-iren Asukai Hospital, Tanaka Asukai-cho 89, Sakyo-ku, Kyoto 606-8226, Japan [7] Okayama Psychiatric Medical Center, Okayama, Japan [8] Division of Gastroenterological, General and Transplant Surgery, Department of Surgery, Jichi Medical University, Tochigi, Japan [9] Division of Gastroenterology, Department of Medicine, Farncombe Family Digestive Health Research Institute, McMaster University, Hamilton, Ontario, Canada [10] Department of Gynecology and Obstetrics, Graduate School of Medicine, Kyoto University, Kyoto, Japan [11] Department of Psychiatry, Seichiryo Hospital, Tsurumai 4-16-27, Showa-ku, Nagoya 466-0064, Japan [12] Kyoto University Hospital, Kyoto, Japan [13] Oku Medical Clinic, 7-1-4 Shinmori, Asahi-ku, Osaka 535-0022, Japan [14] Department of Health Promotion and Human Behavior, Kyoto University Graduate School of Medicine / School of Public Health, Kyoto University, Yoshida Konoe-cho, Sakyo-ku, Kyoto 606-8501,

Japan [15] Division of Rheumatology, Department of Internal Medicine, Showa University School of Medicine, Shinagawa-ku, Tokyo, Japan [16] Department of Nursing, Faculty of Nursing, Kindai University, 1-14-1 Miharadai, Minami Ward, Sakai City, Osaka, Japan [17] Department of Mental Disorder Research, National Institute of Neuroscience, National Center of Neurology and Psychiatry, 4-1-1 Ogawahigashi-cho, Kodaira, Tokyo 187-8502, Japan [18] Kyoto University Office of Institutional Advancement and Communications, Kyoto, Japan

**Corresponding author:** Yuki Kataoka (youkiti@gmail.com) Address: Center for Postgraduate Clinical Training and Career Development, Nagoya University Hospital, 65, Tsurumai-cho, Showa-ku, Nagoya-city, Aichi, Japan

# Abstract

Background: In systematic reviews, data extracted by one reviewer contain more errors than data extracted by two, but double extraction takes longer. Large language models (LLMs) may help improve the efficiency of data extraction. A 2025 position statement by Cochrane, the Campbell Collaboration, JBI, and the Collaboration for Environmental Evidence holds review authors responsible for their synthesis when they use artificial intelligence (AI) and calls for human oversight and transparent reporting, but best practice for meeting these requirements in data extraction has not been established.

Objectives: To develop a no-code tool for LLM-assisted data extraction in which a human verifies every item against its source, and to evaluate the tool’s quote matching and the accuracy of the model output before human verification.

Methods: The SR Data Extraction Plugin is an open-source Chrome extension that stores project data in Google Sheets and Google Drive and calls the LLM with the user’s own application programming interface (API) key. The LLM returns each item with a verbatim quote, which the plugin locates in the PDF text and highlights. The reviewer is asked to accept, edit, or reject every AI value or to mark it as not reported, and values that no human has decided are left out of the final export. The plugin also supports dual review with a reviewer who sees no AI output, adjudication, and an exportable verification log. We evaluated quote matching and, in an evaluation planned before any model was run on the data, compared arm-level numeric data that Gemini 3.8 Flash and Claude Haiku 5.5 extracted from open-access reports of 138 studies in 17 Cochrane reviews with the values entered by the review authors.

Results: In a small check outside the plan, using a third model (Gemini 3.1 Flash Lite), the plugin found 75 of 78 model quotes (96.2%) in the text of two trial reports. Because review authors may take values from sources other than the published reports, we scored only the values stated in the open-access reports. For these values, the sensitivity (the proportion returned correctly), averaged over 14 reviews, was 56.1% (95% bootstrap interval 39.6% to 73.4%) for Gemini 3.8 Flash and 36.3% (21.4% to 53.1%) for Claude Haiku 5.5. Pooled over values, Gemini 3.8 Flash gave no answer at all for 24.4% of these values and a wrong value for 7.9%. Claude Haiku 5.5 gave no answer at all for 50.4% and a wrong value for 6.2%. In an exploratory analysis outside the plan of the 30 studies with the most values, requesting at most two outcomes at a time reduced the values not returned from 55.3% to 0.4% for Gemini 3.8 Flash and from 57.1% to 6.5% for a locally run open-weight model (Qwen4-35B-A3B), but increased wrong values (from 3.7% to 6.9% and from 3.3% to 10.1%). The API cost of Gemini 3.8 Flash was USD 0.055 per study at the list price.

Conclusions: We developed a no-code tool that complies with the guidance on Responsible use of AI in evidence SynthEsis (RAISE 3), in which a human verifies every item that an LLM extracts. The outcome data that the models extracted from the reports of real reviews were often missing or wrong, as in other evaluations of LLMs, so that this step in particular requires human verification. The accuracy of the extraction needs to be improved, and a prospective study is needed to show whether verification with the plugin saves time.

# 1. Introduction

Every analysis in a systematic review depends on the data extracted from the included studies, and these data often contain errors. A methodological review found extraction error proportions of up to 50%, and the errors often influenced effect estimates (1). In a randomized comparison, extraction by one person produced more errors than independent extraction by two people but took 36.1% less time (2). The Cochrane Handbook therefore recommends that outcome data be extracted independently by at least two people, and that multiple reports of the same study be linked (3). Because double extraction takes so much time, review teams have begun to use large language models (LLMs) to assist with it.

Two problems limit the use of LLM-assisted extraction by review teams: access and verifiability. Access is limited by cost and technical skill. Platforms such as Covidence, DistillerSR, EPPI-Reviewer, and Elicit are subscription services that often offer AI extraction only in higher-priced plans (4–8). Most published evaluations ran the models through scripts or chat interfaces, which a review team without programming experience cannot easily reproduce (9–11). Verifiability is limited because a reviewer can take responsibility for an AI-extracted value only if the value can be checked against the source. Otherwise, the reviewer must either accept the AI’s value, which risks automation bias (12), or read the full text again.

To address both problems, we developed the SR Data Extraction Plugin, a Google Chrome extension in which an LLM proposes each value with a verbatim quote, the quote is highlighted on the PDF, and a human reviewer verifies every item. The plugin requires no programming or user-managed server and is released under the MIT License. It is the third in our series of browser-based tools for systematic reviews, after tools for search strategy development (13) and study selection (14). This paper describes the tool and reports an evaluation of its quote matching and of the model output before human verification.

# 2. Related Work

## 2.1 Existing Tools and Evaluations

The reported accuracy of LLMs for data extraction ranges from 68.8% to 96.3% on the same 10 trials (9,10) and was 75.3% in our earlier study of insomnia trials (11), below what use without human verification would require. These evaluations also share several methodological pitfalls (15). Two studies evaluated the whole workflow instead of the model alone. Within six ongoing reviews, extraction by an LLM followed by human verification was as accurate as human-only extraction (91.0% versus 89.0%) and took a median of 41 minutes less per study (16), and a pilot with TrialMind reported higher accuracy and shorter extraction time (17).

Many tools now show a source passage for each AI-suggested value, including Rayyan, Elicit, Nested Knowledge, Laser AI, PICO Portal, and TrialMind (17–22), but their documentation rarely says how the passage is located or whether it is checked against the document. One exception is EvidenceGrid, which matches each quote against the PDF text (23). Other tools provide single components of the workflow. EPPI-Reviewer records LLM coding separately from human coding (24), Rayyan and EviStreams offer blinded dual review with reconciliation (25,26), and AIDE-Web runs in the browser with the user’s own application programming interface (API) key (27,28). Appendix S1 describes these tools in detail.

## 2.2 Unresolved Gaps

The joint position statement holds that evidence synthesists are “ultimately responsible” for their synthesis, that AI “should be used with human oversight”, and that they should “describe any steps taken to verify AI-generated outputs” (29). The statement also asks tool developers to publish information about their tools, in line with the recommendations on Responsible use of AI in evidence SynthEsis (RAISE) (30). We examined the documentation of current tools and could not confirm that the tools meet these requirements in four respects, which we call gaps. First, few tools document an automatic check that the quoted passage is present in the document, or report how often the check succeeds. Second, the data that tools export do not necessarily identify the AI suggestion that the reviewer saw at each decision, and therefore cannot show how the reviewer verified the AI output. Third, to our knowledge, no documented tool pairs a reviewer who sees the AI output with a second reviewer who does not, and carries both through adjudication and agreement statistics (24,26). Fourth, the open-source tools serve a single user (28) or require the review team to deploy and maintain its own server (26).

## 2.3 Contributions

This paper describes an integrated verification workflow whose four components correspond to the four gaps: automatic matching of verbatim quotes, reporting how many quotes are found at each of several matching steps (Sections 3.4 and 4.1), a verification log that records the AI output under review at each decision (Sections 3.5 and 3.7), dual review with a reviewer who sees no AI output (Section 3.6), and team use without a server run by the developers (Section 3.2). We evaluated quote matching and the accuracy of the model output before human verification (Section 4). In the main evaluation, we compared the numbers that two models extracted from the open-access reports of 138 studies with the numbers that the authors of 17 Cochrane reviews had entered, and no human verified the model output for this evaluation. We did not evaluate the workflow with human verification, which would show whether it yields accurate data in less time.

# 3. System Description

Appendix S2 gives a full description of each function.

## 3.1 Workflow

Figure 1 shows the workflow from the list of included studies to the exported data. The user installs the extension, signs in with a Google account, creates a project or continues one started in the TiAb Review Plugin (14), imports the PDFs, groups multiple reports of the same study, and enters the review protocol. The LLM drafts an extraction form from the protocol, the user edits it, and a pilot on two or three studies shows where it needs revision. Acceptance criteria, set before the pilot, compare the AI values with the values that the reviewers decide in the pilot (by default, at least 92% of compared items in agreement and at most 3% of compared items with a false positive, as defined in Section 3.5). The LLM then pre-extracts every item and a human verifies every item against the highlighted source. Optionally, a second reviewer extracts the same data in parallel without seeing any AI output, and an adjudicator resolves the disagreements between the two. Finally, the user exports the data, the verification log, and a draft of the Methods text.

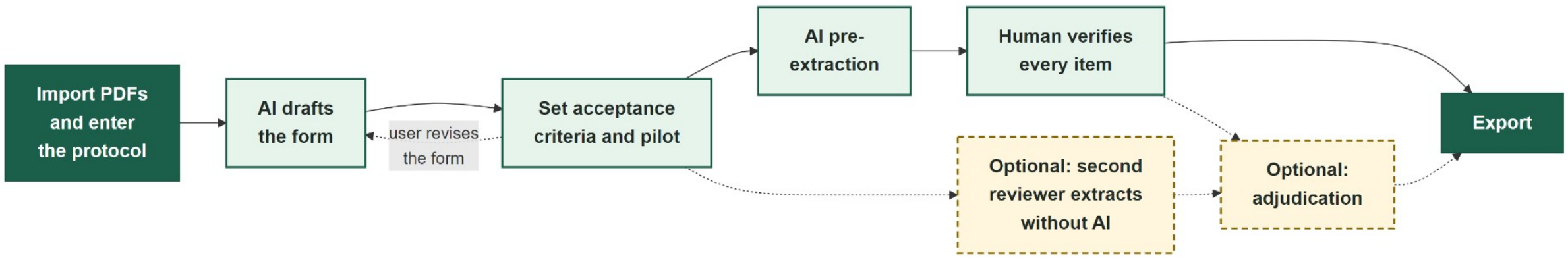

*Figure 1. User workflow. The dashed arrow from the pilot marks the loop in which the user revises the extraction form. The dashed boxes mark the optional steps: a second reviewer who sees no AI output extracts the data in parallel with the reviewer who verifies the AI output, and an adjudicator resolves their disagreements.*

## 3.2 Architecture and Data Model

The system consists of the extension in the user’s browser, the user’s own Google account, and an LLM API accessed with the user’s own key (Figure 2). Data leave the browser and the Google account only in requests to the LLM API, which contain the prompt, the text of the paper, page images for scanned PDFs or when the user enables them, and the protocol when the form is drafted. API keys are stored locally in the browser. The extension can open only the files that the user selects or that it created. The only component hosted by the developers is a static page for selecting Google Drive files, which receives a short-lived access token from the extension and stores nothing.

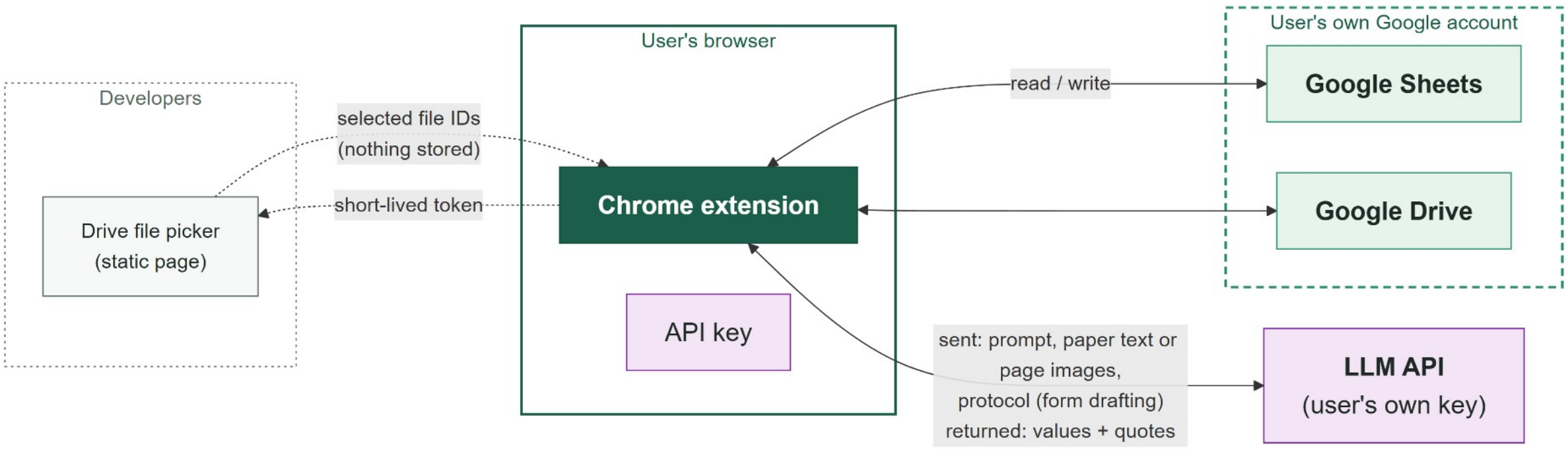

*Figure 2. System architecture. Solid frame: the user’s browser, where the Chrome extension runs and the API key is stored. Dashed frame: the user’s own Google account. Dotted frame: the only component hosted by the developers, a static page for selecting Google Drive files, which receives a short-lived Google access token from the extension, returns the identifiers of the selected files, and stores no data. The API key is stored in the browser.*

Each review is stored as one Google Sheets spreadsheet and one Google Drive folder, and sharing the folder gives collaborators access to both. Following the Handbook’s distinction between studies and reports (3), extraction and verification work at the level of the study, and quote matching works on each report. Every value is labeled with its source: the AI, a human who saw the AI output, a human who did not, or consensus. The tables of extracted values hold the current state. The AI value with its quotes and each human decision are appended to separate records rather than replaced (the append-only record), together with the versions of the form, the prompt, and the extension.

## 3.3 Extraction Form and Pre-extraction

The LLM drafts the extraction form from the protocol and one to three sample papers, giving each item a name, a data type, a unit, the permitted values, and an instruction. The reviewer edits the draft and saves it as a version. Presets cover common outcome data, including the alternative statistics that reports give when the standard deviation is missing, which the tool records as reported without conversion, so that they must be converted before meta-analysis. Templates for RoB 2, ROBINS-I, QUADAS-3, and QUIPS add risk-of-bias items, and the plugin suggests a judgment for each domain from the answers (31–34). We did not evaluate these items or the suggested judgments.

Pre-extraction sends one study per request, with all its reports, and asks the model to return for every item a value, a verbatim quote of at most 300 characters, the page, and a confidence rating. The items are split by section only when a request would exceed the length that the model can process in one request, and the outcome items of a study always stay in one request. The input is the text layer of the PDF, or page images for scanned PDFs. The default model is Gemini 3.8 Flash, and the user can choose models from several providers or a local LLM. Only the models in Section 4 were evaluated. Prompts are versioned, the version is recorded with each extraction, and the public changelog lists the revisions of the extraction prompt from version 1 to version 17 (Appendix S3.1).

## 3.4 Quote Matching and Highlighting

To locate each value, the plugin searches the PDF text for the model’s quote, tolerating differences in formatting, and highlights the match (Appendix S2.6). A highlighted passage can differ from the quote in a digit or a sign, and for scanned PDFs the plugin highlights coordinates returned by the model, which cannot be checked automatically (Appendix S4).

## 3.5 Human Verification

Verification takes place on one screen, with the PDF on the left and the form on the right (Figure 3). For each item, the reviewer accepts the AI value, edits it, rejects it and enters a value, or marks the item as not reported. The form shows the AI value as unverified and leaves the human value empty until the reviewer decides. Items for which the model returned nothing also require a decision. These features and the second reviewer of Section 3.6, who sees no AI output, are the plugin’s countermeasures against automation bias. The plugin warns at export if unverified items remain but does not block the export. In the exported data, an item that no human has decided is left empty, unless the user chooses a draft export that fills it with the AI value and marks it as unverified. Before the pilot, the creator of the review sets acceptance criteria for AI extraction, and after the pilot the plugin reports whether each criterion was met. The default acceptance criteria, an accuracy of at least 92% and a false-positive proportion of at most 3%, take their numbers from the stopping boundaries of the Cochrane Evaluation of (Semi-)Automated Review Methods (CESAR) project, which are defined for sensitivity and for the proportion of major errors (35). In the plugin, a false positive is a value that the AI supplies where the human recorded none, or a different value whose quotes cannot be found in the text. The plugin’s metrics differ from those of CESAR:

its accuracy includes items that are not reported, and a wrong value whose quote is found in the text counts as a wrong value (in the plugin’s term, a misclassification), not as a false positive. The defaults are therefore a starting point for the review team, not an application of CESAR, and a pilot of two or three studies cannot show that the criteria hold for the remaining studies.

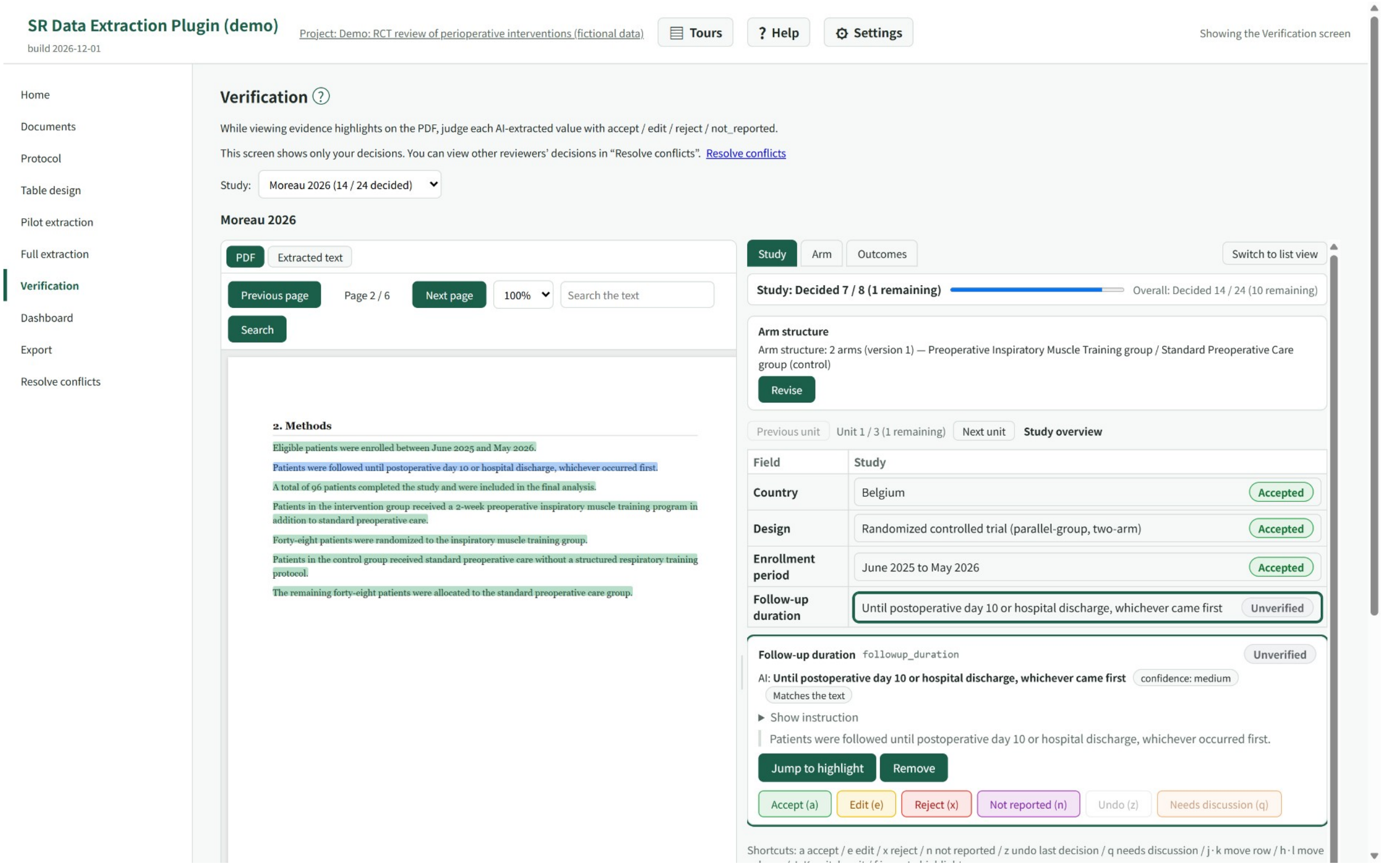

*Figure 3. Verification screen, shown with fictional demonstration data. Left: the PDF, with the quote for the selected item highlighted in blue and the quotes for accepted items in green. Right: the extraction form with the state of each item and the four decisions. The selected item is unverified: the form shows the AI value, marked as unverified, and no human value exists until the reviewer decides. The label “Matches the text” means that the quote was located in the PDF. It does not indicate whether the value is correct. Captured from a demonstration build of version 0.36.2, the version described in this paper.*

## 3.6 Independent Dual Review and Adjudication

A second reviewer can be assigned to work without AI. This reviewer sees no quotes, highlights, AI values, or the AI’s suggested list of arms for the study, and cannot tell whether AI extraction has been run. The separation holds within the extension only, because anyone who opens the spreadsheet directly can see all values. Independence beyond the extension therefore relies on an agreement among reviewers not to open the spreadsheet. When two reviewers have finished a study, an adjudicator first pairs the arms that the two reviewers defined (for example, links each reviewer’s placebo arm), then compares their values item by item, and records the consensus. The plugin reports percent agreement and Cohen’s kappa (36), treating each distinct value as one category, so that for numbers it measures exact agreement and not closeness. A cell that only one reviewer has filled is listed as a disagreement but left out of these statistics. The plugin also flags studies in which both reviewers saw the AI output. It can also compare the AI values with the human values of a completed review.

## 3.7 Export, Reporting, and Availability

The plugin exports study characteristics, results in long format for meta-analysis, and a verification log, exported from the append-only record, in which each row records one decision, together with the AI value and quotes that the reviewer saw and the versions of the form, the prompt, and the extension. It also drafts the data extraction paragraph of the Methods section to cover item 9 of PRISMA 2020 (37) and the reporting items of the position statement (29). The plugin is available on GitHub (https://github.com/youkiti/sr-data-extraction-plugin) and the Chrome Web Store, and each release is archived on Zenodo (DOI 10.5281/zenodo.24488767 for version 0.36.2, described here). A public changelog lists every change that can alter AI output. Gemini offers a free tier, but Google may use content submitted on it to improve its products, and human reviewers may read it (38). Teams should therefore check whether sending their papers to the free tier is compatible with the licenses of the papers and the rules of their institutions.

# 4. Evaluation

We evaluated whether LLM-returned quotes can be located in the PDF (Section 4.1) and how accurately the models extract the numeric data of Cochrane meta-analyses (Section 4.2). The second evaluation followed a plan written before any model was run on the data, which fixed the models, the prompt version, the model settings (temperature and reasoning effort), and the primary metric (39). The plan was posted in the public repository of the plugin on 22 November 2026, and the repository history keeps each revision (Section 7). The quote matching check of Section 4.1, the third model in Table 2, and the analyses of Sections 4.3 and 4.4 were outside the plan. All analyses assessed the output of the models before human verification. Box 1 defines the terms used.

### Box 1. Terms used in the evaluation

- *Gold standard*: the arm-level numbers that the authors of 17 Cochrane reviews entered for dichotomous and continuous outcomes. One *benchmark item* is one analysis of one study (not an item of the extraction form), and one *value* is one number for one arm, such as the number of events, the number of participants, a mean, or a standard deviation.
- *Reference labels*: what the open-access reports of a study, taken together, say about each gold value. *Reported*: a report states the value. *Derivable*: it follows by simple arithmetic from values the reports state. *Different value*: the reports state the same quantity with a different value. *Not in the documents*: the reports do not state it. The labels were assigned by two LLMs that read the reports (Claude Opus 5.5 and GPT-6 Astra) and adjudicated by one author (Section 4.2).
- *Outcomes of a value labeled reported*: the model returned the gold value, returned a wrong value, marked the value as not reported, or did not return it. The last three are the *missed values*.
- *Matching stages*: after normalization, a quote is matched *exact* (on or next to the page that the model reported, so that ‘exact’ refers to the page, not to the absence of normalization), *normalized* (anywhere in the document), or *fuzzy* (with differences of no more than 15% of its length), or it has *failed*. The *verbatim rate* is the proportion of quotes matched at the exact stage, and the *matching success* the proportion matched at any stage.
- *Sensitivity*: among values labeled reported, the proportion for which the model returned the gold value. The primary metric averages it over the reviews that have such values.
- *Accuracy* has two specific meanings in this paper. Outside these two uses, accuracy has its general meaning of agreement with the gold standard, and the primary metric is the sensitivity. In Table 2, it counts values labeled reported for which the model returned the gold value and values not in the documents that the model marked as not reported. In the plugin’s acceptance criteria (Section 3.5), it covers every item of the form, including items that are not reported.
- *Two uses of 92%*: CESAR, which evaluates tools in stages, drops a tool from further evaluation when its sensitivity at an interim analysis falls below 92% (its stopping boundary). The plugin’s default acceptance criterion is an accuracy of at least 92%, a number taken from CESAR but applied to a different metric (Section 3.5). Neither was used to accept or reject the plugin in this evaluation.

## 4.1 Quote Matching: Can the Returned Quotes Be Located in the PDF?

In a feasibility check outside the evaluation plan, we ran the matching procedure on the reports of two open-access trials, one report typeset in a single column and one in two columns, with a 15-item form that deliberately included items reported in tables, two input modes, and Gemini 3.1 Flash Lite at temperature 0. One input mode was the text layer, as in the plugin, and the other was the PDF file sent to the model directly, which the plugin does not use. The four runs returned 80 values, because items for arms and outcomes were returned once for each arm or outcome, and 78 of them came with a quote. Of these 78 quotes, 75 (96.2%) were located: 69 by exact match, none by normalized match, and 6 by fuzzy match (Table 1). Matching success was 97.4% with text input and 94.9% with PDF input. All three failures joined separate sentences with an ellipsis, and we added a rule against this to the prompt. Twelve quotes matched more than one location, and the reviewer can switch between the candidates. With only two reports, these figures show that matching is feasible but do not estimate its performance. A successful match shows that the quote, or in the fuzzy stage a close copy of it, is in the source. It does not show that the value is correct or that the quote supports it.

Table 1. Quote matching results for 78 quotes from the reports of two open-access trials. The verbatim rate is the proportion of quotes matched at the exact stage, after normalization, and the matching success is the proportion matched at any stage. Items about arms and outcomes yielded one quote per arm or outcome.

| Subset | n | Exact | Normalized | Fuzzy | Failed | Verbatim rate | Matching success |
|---|---|---|---|---|---|---|---|
| Overall | 78 | 69 | 0 | 6 | 3 | 88.5% | 96.2% |
| Input: PDF file | 39 | 32 | 0 | 5 | 2 | 82.1% | 94.9% |
| Input: extracted text | 39 | 37 | 0 | 1 | 1 | 94.9% | 97.4% |
| Report: single-column | 38 | 36 | 0 | 2 | 0 | 94.7% | 100.0% |
| Report: two-column | 40 | 33 | 0 | 4 | 3 | 82.5% | 92.5% |
| Form item: one per study | 32 | 29 | 0 | 2 | 1 | 90.6% | 96.9% |
| Form item: one per arm | 24 | 21 | 0 | 2 | 1 | 87.5% | 95.8% |
| Form item: one per outcome (reported in tables) | 22 | 19 | 0 | 2 | 1 | 86.4% | 95.5% |

## 4.2 Main Evaluation: How Accurately Do the Models Extract Arm-Level Numbers Before Human Verification?

**Methods.** We built this retrospective evaluation from Cochrane-bench, a benchmark of completed Cochrane reviews whose full text is open access (40,41). The gold standard is the arm-level numbers that the review authors entered for dichotomous and continuous outcomes in 17 reviews. These were all the reviews in Cochrane-bench with such outcomes, and we did not calculate a sample size. They covered reproductive, maternal, and newborn health (6 reviews), infectious diseases (3), tobacco and e-cigarette use (3), neurology and rehabilitation (3), liver disease (1), and falls in care facilities (1). Of 144 studies with such data, 6 had no report available as PDF, leaving 138 studies, 1,073 benchmark items (one analysis of one study), and 5,080 values (one number for one arm). All available reports of a study were given together. Because review authors may take values from supplements, registries, or the investigators, each value carries a reference label that states what the open-access reports say: *reported*, *derivable* by simple arithmetic, *different value*, or *not in the documents*. Two LLM readers (Claude Opus 5.5 and GPT-6 Astra) labeled every value independently. Every label other than *not in the documents* had to be supported by a quote containing the value, and one author (Y.K.) adjudicated the disagreements. The final labels were 2,325 *reported*, 247 *derivable*, 112 *different value*, and 2,396 *not in the documents* (Appendix S3). Each study was sent in one request with the prompt (version 17) and the settings of the released plugin (temperature 0 where the model accepts it, and reasoning effort low, a model setting that controls how much internal reasoning the model performs before it answers), as the plugin also does for these outcome items. Each benchmark item was given the analysis, outcome, arm names, data type, and the review authors’ footnotes, but not the gold values. We ran Gemini 3.8 Flash, the default model, and Claude Haiku 5.5 once each. Claude Sonnet 5.5 was also named in the plan, but in a test run on four studies before the evaluation it returned far fewer values than the other two models (28 of 104) and was not run. Qwen4-35B-A3B, an open-weight model run on a local server, was added later and was run only in the exploratory analysis of Section 4.4. The primary metric was sensitivity, following CESAR (35): among values labeled reported, the proportion for which the model returned the gold value, calculated for each review and averaged over the 14 reviews that had at least one value labeled reported, with a 95% bootstrap interval that resampled reviews and then studies within reviews.

**Results.** All 276 requests of the two models named in the plan (138 studies each) returned a response. Sensitivity was 56.1% (95% bootstrap interval 39.6% to 73.4%) for Gemini 3.8 Flash and 36.3% (21.4% to 53.1%) for Claude Haiku 5.5, a difference of −19.8 percentage points (Claude Haiku 5.5 minus Gemini 3.8 Flash, −31.7 to −9.6) (Table 2). Most of the missed values were not returned at all. Pooled over the values labeled reported, Gemini 3.8 Flash returned a wrong value for 7.9%, marked 7.6% as not reported, and returned no value for 24.4%, and Claude Haiku 5.5 returned a wrong value for 6.2%, marked 12.0% as not reported, and returned no value for 50.4%. Among the values labeled reported for which the models returned a number, 11.6% and 16.5% were wrong. GPT-6.2 Sol, added outside the plan and run under different conditions (through OpenAI’s Codex command-line program, which the plugin does not use, with its reasoning effort chosen on 10 of the same studies), had a sensitivity of 46.7%. It returned an entry for every value but marked 25.0% of the values labeled reported as not reported. The matching success of the returned quotes was 97.5% to 100% across the three models. The API cost per study was USD 0.055 for Gemini 3.8 Flash at the list price (USD 0.027 at a discounted price valid until 31 December 2026) and USD 0.005 for Claude Haiku 5.5. These costs depend on the number of items requested and returned, and do not include the reviewers’ time. CESAR drops a tool from further evaluation when its sensitivity at an interim analysis falls below 92% (35), and both models were far below this stopping boundary. As the evaluation plan had specified, we did not use this boundary to accept or reject the plugin, because the plugin is designed for human verification of every value.

Table 2. Extraction of arm-level numeric data from the reports of 138 studies in 17 Cochrane reviews (1,073 benchmark items, 5,080 values, one run per model).

| Metric | Gemini 3.8 Flash (default) | Claude Haiku 5.5 | GPT-6.2 Sol ¶ |
| --- | ---: | ---: | ---: |
| Access | API | API | Codex command-line interface |
| Temperature | 0 | not accepted by the model | not set |
| Reasoning effort | low (default) | low (default) | medium |
| Sensitivity, averaged over 14 reviews (primary metric, 95% bootstrap interval) | 56.1% (39.6% to 73.4%) | 36.3% (21.4% to 53.1%) | 46.7% (29.8% to 61.9%) |
| Sensitivity, pooled over values | 60.1% | 31.4% | 64.6% |
| Values labeled reported: wrong value returned | 7.9% | 6.2% | 10.4% |
| Values labeled reported: marked as not reported by the model | 7.6% | 12.0% | 25.0% |
| Values labeled reported: not returned | 24.4% | 50.4% | 0% |
| Values labeled not in the documents: number returned | 6.1% | 3.7% | 6.3% |
| Values labeled derivable: gold value returned | 17.0% | 6.9% | 3.6% |
| Correct answers among values labeled reported or not in the documents (for the latter, marking the value as not reported is correct) | 44.9% | 32.0% | 79.3% |
| Gold value returned, among all 5,080 values (regardless of reference label) § | 28.5% | 14.7% | 29.8% |
| Matching success of quotes | 97.5% | 100% | 100% |
| API cost, USD per study, list price | 0.055 ‡ | 0.005 | not applicable |
| Median response time | 17.6 s | 13.5 s | 63.0 s |

Footnote to the primary metric: the difference in mean sensitivity (Claude Haiku 5.5 minus Gemini 3.8 Flash) was −19.8 percentage points (95% bootstrap interval −31.7 to −9.6), computed from the same 2,000 bootstrap samples as the intervals. Denominators: the mean sensitivity averages over the 14 reviews with at least one value labeled reported. The pooled sensitivity and the three rows on values labeled reported have the 2,325 such values in their denominator, the row on values not in the documents has the 2,396 such values, and the row on derivable values has the 247 such values. The row on correct answers among values labeled reported or not in the documents has 4,721 values in its denominator, and a value not in the documents counted as correct when the model marked it as not reported. The row on the gold value returned among all values has all 5,080 values in its denominator. The response time is the wall-clock time of one successful request, from sending it to receiving the response. ‡ Cost of Gemini 3.8 Flash: USD 0.027 at the discounted price valid until 31 December 2026. § Row on all values for which the gold value was returned: besides values labeled reported (1,398, 730, and 1,501 for the three models in column order) and derivable (42, 17, and 9), these values include 8 values labeled not in the documents and 1 labeled different value for Gemini 3.8 Flash, 2 values labeled not in the documents for Claude Haiku 5.5, and 1 of each for GPT-6.2 Sol. These may reflect errors in the reference labels or values that the models did not take from the reports. ¶ GPT-6.2 Sol column: added outside the evaluation plan after the two models named in the plan had been scored, and not part of the planned comparison. GPT-6.2 Sol was run through the Codex command-line interface rather than through an API that the plugin supports, so its cost is not comparable and is not reported. Its reasoning effort (medium) was chosen after a pilot run of low and medium effort on 10 of the 138 studies.

## 4.3 Analyses Outside the Plan: How Do the Models Perform on Other Benchmarks?

After the results of Section 4.2 were known, we placed this sensitivity beside other benchmarks in two analyses that were not in the plan as first written (Appendix S5). The comparison reported here was added to the evaluation plan (version 1.6) before any model was run on its data. On the test set of an open benchmark of 110 randomized controlled trials (RCTs) (42), the prompt of the released plugin with Gemini 3.8 Flash extracted all values of a comparison correctly for 69.0% of binary and 51.3% of continuous outcomes from the trial texts distributed with the benchmark, compared with published values of 65.5% and 48.7% for GPT-4. Appendix S5 also reports a second comparison, in which Claude Haiku 5.5 was run outside the plugin on the full Cochrane-bench.

## 4.4 Exploratory Analysis Outside the Plan: Do Smaller Requests Reduce the Values Not Returned?

Because the proportion of values not returned rose with the number of values requested in a study (Section 5.2), we ran an exploratory analysis. We selected the 30 studies with 44 or more requested values (9 reviews, 938 values labeled reported in 6 of them) and sent the outcome items of each study in requests of at most two outcomes, instead of one request per study, with a later version of the prompt (version 18). Gemini 3.8 Flash with one request per study is the mean of three runs, and every other condition was run once (Appendix S5, Tables S1 and S2). With Gemini 3.8 Flash, the proportion of values labeled reported that were not returned fell from 55.3% with one request per study to 0.4% with smaller requests, and the sensitivity pooled over values rose from 36.7% to 78.4%. Smaller requests also produced more errors: the proportion of these values marked as not reported rose from 4.2% to 14.3% and the proportion returned with a wrong value from 3.7% to 6.9%, and numbers were returned for 11.1% of the values not in the documents, against 4.4%. Qwen4-35B-A3B changed in the same direction (values not returned, from 57.1% to 6.5%, and pooled sensitivity, from 35.5% to 73.3%), with larger increases in wrong values (3.3% to 10.1%) and in numbers returned for values not in the documents (5.0% to 16.4%). Gemini 4 Hydrogen, run with smaller requests only, reached a pooled sensitivity of 77.1%. Because the full text is sent again with every request, smaller requests raised the API cost of Gemini 3.8 Flash from USD 0.035 to USD 0.201 per study at the discounted price. The released plugin still sends all outcome items of a study in one request.

# 5. Discussion

## 5.1 Design Rationale

In the plugin, the LLM proposes values and a human verifies every item. The position statement makes review authors responsible for their synthesis (29), and no model in our evaluation came close to the 92% sensitivity below which CESAR drops a tool from further evaluation. Most of the missed values were not returned at all. A reviewer who checked only the values that the AI proposed would overlook them, and every item, including those that the AI left empty, therefore requires a decision. In an exploratory analysis, smaller requests almost removed the values not returned in large studies but increased the wrong values and the numbers returned for values not in the documents (Section 4.4). Smaller requests would therefore change what the reviewer has to look for, from missing values to wrong ones, rather than remove the need to verify every item. Until further evaluations show otherwise, the plugin should be used only under human oversight, with a reviewer verifying every value. Without this verification, the AI output could invalidate the findings of a review, because values that the model did not return would be missing from its meta-analyses and wrong values would enter them. A prospective study of a similar workflow with another tool found accuracy at least equal to that of human-only extraction in less time (16), but it does not show the effect of this plugin.

We locate evidence by matching verbatim quotes instead of accepting coordinates or citations from the model, because string matching can be checked automatically and works in the same way for every provider (43–45). We use Google Sheets and Google Drive as the backend because they are free, can be shared in one step, and are familiar to researchers (14). Because collaborators can open the spreadsheet directly, however, the separation of the second reviewer from the AI output holds only within the extension, and the append-only record is kept by the extension and not enforced by the storage.

The position statement also asks tool developers to make public how their tools work and how they were evaluated (29). The source code, documentation, changelog, and known errors are public, and we checked the plugin against the questions that RAISE 3 (draft version 4.0) poses to developers who hand over an AI tool to review teams (its Responsible Handover tool), covering intended use, logging, human oversight, data handling, and cost, and corrected the gaps we found (Appendix S6) (30). The sensitivity of 36% to 56% in our evaluation should not be compared directly with the higher accuracy reported for other tools on study characteristics (46). Reproducing the arm-level numbers of meta-analyses is harder (42,47), and the data in published meta-analyses themselves contain errors (48,49). A closer reference point is a benchmark of 110 RCTs, on whose test set GPT-4 extracted all values of a comparison correctly for 65.5% of binary and 48.7% of continuous outcomes (42). On the trial texts distributed with the same test set, the prompt of the released plugin with Gemini 3.8 Flash reached 69.0% and 51.3% (Section 4.3). Because this metric requires every value of a comparison to be correct and differs from the sensitivity in Table 2, the comparison is only approximate.

## 5.2 Limitations

The main evaluation covers only open-access reviews and reports, arm-level numbers of dichotomous and continuous outcomes, and reports with a text layer. Our results therefore apply to reviews that extract arm-level dichotomous and continuous data from such reports, and they do not show how well the plugin serves other types of data, such as time-to-event data or study characteristics, or reports in languages other than English. Of the 2,325 values labeled reported, the two LLM readers marked 253 as found only in figures, but 186 of these also appeared in the text layer of the reports, often in tables, so that this mark does not identify the values that a text-reading tool cannot reach (Appendix S3.2). Each benchmark item was given the names of the arms and the footnotes of the completed review, which a review team would not have before extraction and which make the task easier than in practice. The reviews and reports are open access and may have been in the training data of the models. The reference labels were produced by LLM readers with adjudication by one author. In recorded deviations from the plan, part of the adjudication was delegated to a third LLM, and some agreed labels were accepted without review. In samples of agreed labels, the author changed about 5%, and label errors remain possible. Each model was run once. We classified each value only by whether it was reported and whether the model returned it correctly, and we did not grade the severity of errors, such as their effect on the meta-analysis. Like the plugin, the main evaluation requested all outcome items of a study in one call, and the proportion of values not returned rose with the number of values requested: Gemini 3.8 Flash did not return 1.5% of the values requested from studies with 12 or fewer values and 64.6% of those requested from studies with 44 or more, although no response came near the limit on output tokens (Appendix S3.2). Smaller requests reduced this proportion in an exploratory analysis, at the price of more wrong values (Section 4.4). Access to the plugin is not equal for all teams: each team needs an API key, the API is paid per use, and content submitted on the free tier of Gemini may be used to improve Google’s products (Section 3.7). Unlike the subscription platforms (Section 1), however, the plugin itself is free, and the API cost of the default model was USD 0.055 per study at the list price (Section 4.2). Running LLMs also consumes energy in the providers’ data centers, an environmental cost that adds to the monetary cost of each extraction, and we did not measure the energy used in this evaluation. The prompt was developed on a separate, nonpublic dataset of insomnia trials (11). Most importantly, we evaluated the output of the models and not the data that a review team obtains after verification. We did not measure verification time, whether matched quotes support the values, the effect of the countermeasures against automation bias, agreement between reviewers in real projects, or usability (Appendix S3.1 gives the full list).

## 5.3 Future Work

A prospective evaluation in ongoing reviews should measure verification time, the accuracy of the final data, and the agreement between reviewers who see the AI output and reviewers who do not, possibly within a shared framework such as CESAR (35). The evaluation should be extended to diagnostic accuracy tables, effect estimates, study characteristics, and values in figures. Smaller requests (Section 4.4) should be evaluated in all studies, with criteria set in advance and with the wrong values they add weighed against the values they recover, and usability should be assessed with a standardized instrument (50).

# 6. Conclusion

We developed a browser-based, no-code tool for data extraction in systematic reviews that complies with RAISE 3. In the reports of real reviews, the outcome data that the models extracted were often missing or wrong. This accuracy is similar to that reported for other LLMs on the extraction of arm-level outcome data, and it shows that the verification of every item by a human is still essential. The next steps are to improve the accuracy of extraction and to test, in a prospective study, whether verification with the plugin saves time.

# 7. Availability and Reproducibility

The source code and documentation of the SR Data Extraction Plugin are publicly available at https://github.com/youkiti/sr-data-extraction-plugin under the MIT License, and the extension can be installed from the Chrome Web Store without programming. The repository contains the quote matching experiment of Section 4.1 with its data, the evaluation plan with its recorded deviations (`docs/evaluation-plan.md`), the harness and procedure of the main evaluation (`experiments/cochrane-numeric-benchmark/`), and the scripts used to measure the speed of batch extraction with concurrent requests. The extraction prompt is located at `src/features/extraction/skills/extractData.ts`. The gold standard and the reference labels of the main evaluation are deposited on Zenodo as part of Cochrane-bench, and their files are available on request through the record pages. The 14 reviews licensed CC BY or CC BY-NC are in two records under those licenses (doi:10.5281/zenodo.24822160 and doi:10.5281/zenodo.24822162) (40,41). The other 3 reviews (7 studies, 152 values) are licensed CC BY-NC-ND, and their numbers are in a third record without a license (doi:10.5281/zenodo.24852473), which is provided only for peer review and verification of results (51). Version 1.0.1 of each record adds the reference labels of its values. The insomnia dataset used during development (Section 5.2) is not public. With these materials, others can rerun the main evaluation, but their results may differ because providers update or retire model versions, and the data of the 3 CC BY-NC-ND reviews are available only for peer review and verification.

# 8. Ethics, Funding, and Conflicts of Interest

This study did not involve human participants and used only published reports and the data of completed reviews, so ethics approval was not required.

This research was supported by AMED under Grant Number JP26rea522132 and by JSPS KAKENHI Grant Number 25K13585. The funders had no role in the development of the tool, the design of the evaluation, the analysis, the interpretation of the results, or the writing of the manuscript.

The authors developed the tool described in this paper and receive no income from it. R.S. reports grants from the Osake-no-Kagaku Foundation, speaker’s honoraria from Otsuka Pharmaceutical Co., Ltd., Nippon Shinyaku Co., Ltd., and Takeda Pharmaceutical Co., Ltd., outside the submitted work. T.A.F. has patents 2020-548587 and 2022-082495 pending, and intellectual properties for Kokoro-app licensed to Mitsubishi-Tanabe. The remaining authors declare no competing interests.

# Supplementary Appendix

SR Data Extraction Plugin: A Browser-Based Tool for AI-Assisted Data Extraction with Source Highlighting and Human Verification in Systematic Reviews

## Appendix S1. Related Work in Detail

### S1.1 Technical Landscape of Data Extraction Tools

Tools that support data extraction can be categorized along two dimensions: the automation technique and the deployment model. The Systematic Review Toolbox catalogs such tools (1).

Server-based platforms such as Covidence, DistillerSR, EPPI-Reviewer, Nested Knowledge, Elicit, and Rayyan provide extraction forms, and several now suggest values with AI, but their backends are proprietary (2–7). SRDR+, the free platform for collaborative extraction, offered no AI extraction and has since closed (8).

Evaluations of LLMs for data extraction report accuracy that is promising but short of what unsupervised use would require. In a proof-of-concept study of 10 randomized controlled trials (RCTs) and 160 data elements, Claude 2 reached an accuracy of 96.3% (9). On the same articles, GPT-4 reached 68.8%, mostly because of errors in the plug-in that read the PDFs (10). When two LLMs extracted the same variables, their concordant responses had an accuracy of 0.94, against 0.41 to 0.50 for discordant ones (11). In our earlier study of RCTs from a systematic review of cognitive behavioral therapy for insomnia, o3 reached an accuracy of 75.3%, and string variables were extracted more accurately than numeric ones (12). For the Elicit platform, extracted values agreed in 90% of cases across user accounts, but the supporting quotes agreed in only 46% (13). The differences among these figures reflect the difficulty of the items and the datasets as much as the models, and evaluations of this kind share several pitfalls (14). Two studies evaluated the workflow rather than the model. A study within six ongoing reviews compared extraction by an LLM followed by human verification with human-only extraction: accuracy was 91.0% versus 89.0%, the proportion of major errors 2.5% versus 2.7%, and the AI-assisted process was a median of 41 minutes shorter per study (15). In a pilot with the TrialMind pipeline, collaboration between humans and AI increased extraction accuracy by 23.5% and reduced time by 63.4% (16).

Before LLMs, the semi-automated tool Dextr had already reduced the median extraction time by about half (436 versus 933 seconds per study) at a small cost in recall (17). A living systematic review gives the wider picture: of 117 publications on the automation of data extraction, nine implemented a publicly available tool (18). Most of these studies ran the models through scripts or chat interfaces, outside any extraction tool.

Many tools now show a source passage for each AI-suggested value, but how the passage is located, and whether it is checked against the document, is rarely documented. Rayyan’s Auto Extraction opens the PDF beside the extraction form, highlights the source of each answer, and lets the reviewer accept, refine, or override it. It requires text-searchable PDFs and cannot read scanned, image-based ones (19). Elicit states that it always provides supporting quotes from the paper (20). Nested Knowledge can attach to each recommendation an annotation within the abstract or full text and can require the reviewer to accept or reject each suggestion (21). Laser AI connects each suggested value to underlined text in the PDF, which the reviewer accepts or rejects (22). PICO Portal, according to the vendor, highlights supporting passages for the reviewer’s assessment (23). The documentation we read does not describe how the passage is located or whether it is checked against the text. One service, EvidenceGrid, does state that it matches each generated quote against independently extracted PDF text, and reports 87 of 88 quotes located after repair in a developer-run acceptance test (24). Among open-source tools, AIDE and its browser version AIDE-Web run on the client with the user’s own API key and have a human confirm each data point, for a single user (25,26). EviStreams, released under the Apache-2.0 licence, offers reviewer-blinded dual review with adjudication, but it is a server application (27). TrialMind lets users click an extracted value to view the source text that the model referenced (16). EPPI-Reviewer records LLM coding under the name of the robot, separately from human coding, so that the two can be compared (28). Rayyan’s data extraction stage offers a blind mode in which each collaborator sees only their own answers, and it flags unmatched answers for reconciliation once blinding is lifted (29). The documentation does not say whether answers populated by Auto Extraction are hidden from a blinded reviewer. Existing systems thus already support several components of AI-assisted extraction, including source-linked suggestions, acceptance or rejection of individual suggestions, blinded dual extraction with flagging of discrepant answers, separate records of LLM and human coding, and matching of quotes against the PDF text, and an open-source browser-based implementation is available. We therefore position the SR Data Extraction Plugin as an implementation and evaluation of an integrated verification workflow. To our knowledge, the specific combination described here (mechanical quote matching, explicit item-level decisions, an independent reviewer who sees no AI output, and exportable decision records that preserve the AI output under review) has not been documented in the systems we examined.

## S1.2 Unresolved Gaps

In 2025, Cochrane, the Campbell Collaboration, JBI, and the Collaboration for Environmental Evidence issued a joint position statement on the use of AI in evidence synthesis (30). The statement holds that evidence synthesists are “ultimately responsible” for their synthesis, including the decision to use AI, that AI “should be used with human oversight”, and that any use of AI that “makes or suggests judgements” should be “fully and transparently reported”. It names the extraction of data from a study among such uses, and it asks authors to “describe any steps taken to verify AI-generated outputs”. It also asks tool developers to make information about their tools publicly available, in line with the Responsible use of AI in evidence SynthEsis (RAISE) recommendations (31), whose third part (RAISE 3) builds on the Responsible Handover framework to set out the information that a tool development team should make available when it deploys a tool. For data extraction, these requirements mean that review authors must be able to verify each AI-suggested value and to report how they did so.

Measured against these requirements, current tools leave four gaps. First, source-linked suggestions do not, by themselves, establish that the quoted passage is present in the document. A mechanical check is rarely documented, and its stage-by-stage results and failures are rarely reported. Without such a check, the reviewer either trusts the location that the AI gives or reads the full text again. Second, tools export the extracted data, but the exports do not necessarily identify the AI suggestion that the reviewer was looking at when each decision was made, so they cannot be attached as an account of how the AI output was verified. Third, duplicate extraction and adjudication are established functions, and EPPI-Reviewer records LLM coding separately from human coding so that the two can be compared (28). EviStreams blinds each of two reviewers to the other’s entries, but not to the AI pre-fill (27). To our knowledge, however, no documented system pairs a reviewer who is assisted by the AI with a second reviewer who is kept unexposed to the AI output, and carries both through adjudication and agreement statistics in one environment. Fourth, access remains limited for review teams. An open-source tool that runs entirely in the browser with the user’s own API key now exists (26), but it is built for a single user: it documents no shared project data, no reviewer roles, and no reconciliation between reviewers. EviStreams, an open-source platform that supports dual review with adjudication, runs on a server stack with a database and task workers, and its public instance is a demonstration. A team that wants to use it for its own review must deploy and maintain its own server (27). Teams that need these functions therefore either pay for a subscription or bear the cost of hosting and maintaining a server themselves.

# Appendix S2. System Description in Detail

## S2.1 User Workflow Overview

The SR Data Extraction Plugin is a Google Chrome extension that carries a review team from the list of included studies to the exported data. Figure 1 of the main text shows the workflow.

The seven steps in Figure 1 of the main text fall into four phases: setup, form design, extraction with verification, and export. In the setup phase, the user installs the extension from the Chrome Web Store, signs in with a Google account, and creates a project, either from scratch or by taking over the included studies and the PDF folder of a TiAb Review Plugin project. The user then imports the PDFs, groups multiple reports of the same study, and enters the review protocol. In the form design phase, the LLM drafts the extraction form, the user edits it, and a pilot extraction on two or three studies shows where the form needs revision. Drafting and piloting repeat until the form is stable. Acceptance criteria for the AI output are fixed before the pilot and checked against its results. In the third phase, the LLM pre-extracts every item for all studies, and a human verifies every item against the highlighted source. Optionally, a second reviewer extracts the data without seeing any AI output, and an adjudicator resolves the disagreements. Larger teams can divide the studies among review sets after a common set of calibration studies. In the export phase, the user downloads the data, the verification log, and a draft of the Methods text.

## S2.2 Architecture

The system involves only three parties: the extension running in the user’s browser, the user’s own Google account, and an LLM API that the user has contracted. The developers operate no application backend (Figure 2 of the main text).

Data leave the user’s browser and Google account only for the LLM API: the text of the paper, page images for scanned PDFs or when the user turns them on, the review protocol and sample papers when the form is drafted, and the prompt. The handling of these data then follows the terms of the provider and of the user’s contract with it. The prompts and responses are logged in the project’s Drive folder. API keys are stored locally in the browser, without encryption. Access to the Google account is kept to a minimum: the extension reads the email address of the signed-in user and can open only the files that the user selects or that the extension itself created. It cannot read the rest of the user’s Drive or spreadsheets. One component is hosted by the developers: because of a restriction on extension pages, the file selection dialog for Google Drive is a static page that we publish. When the user selects files, the extension checks the requesting tab, the page address, and a single-use value, and then passes the page a short-lived Google access token limited to the files that the user selects or that the extension created. The page uses the token only to call Google Picker and returns the identifiers and names of the selected files to the extension. It stores nothing and sends the token nowhere else.

Because a review runs for weeks over unreliable networks and rate-limited APIs, the extension is built to tolerate interruption. When the connection drops, decisions are kept locally and sent later. A batch extraction that stops midway resumes from the remaining studies. When the LLM or Google APIs signal a rate limit, the extension waits and resends with increasing intervals, and failures on the Google side are logged so that their cause can be traced.

## S2.3 Data Model

Each review is stored as one Google Sheets spreadsheet and one Google Drive folder, and sharing the folder gives collaborators access to both. The data model separates studies from reports: extraction, verification, and export operate on the study, whereas quote matching and highlighting operate on the individual document, which mirrors the Handbook’s distinction between studies and reports (32). The extracted information has four levels: characteristics of the study, information on each arm, results for each outcome at each time point, and domain-level risk-of-bias judgments. Study characteristics are held in wide format with one row per study, and the other three levels in long format, so that they can be passed directly to the preparation of a meta-analysis. The arm structure of each study is proposed by the AI and confirmed by a human.

Every value carries a label of who produced it. The label distinguishes four sources: the AI, a human who saw the AI output, a human who did not, and consensus. Duplicate extraction and adjudication both rest on this distinction. The tables of extracted values hold the current state and are updated when a value changes. The evidence that the AI gave and each human decision, including a withdrawn one, are appended to separate records rather than replaced, and the extraction form and the protocol are kept as versions. Each decision also records the AI value and the quotes that the reviewer was shown at that moment, together with the version of the extension at the time of the decision and the version that produced the AI evidence. For a consensus value, the record states whether it was taken from one of the reviewers or entered by the adjudicator, and whether the adopted value had been accepted from the AI. It is therefore possible to trace when, by whom, under which version of the form and of the tool, and on the basis of which AI output each value was decided. The column definitions are documented in the source repository.

## S2.4 Extraction Form: AI Draft and Templates

The LLM drafts the extraction form from the review protocol and one to three sample papers, and the reviewer edits the draft before use. The protocol can be typed in or uploaded as a Markdown or Word file. For each item the draft gives a name, a data type, a unit, the permitted values, and an instruction for extraction. The reviewer edits the draft in a table editor and saves it as a version. The draft adapts to the type of review: comparison of interventions, diagnostic test accuracy, prognosis, or scoping.

Presets cover the items that reviews most often share. For dichotomous and continuous outcomes, the presets include items for the alternative statistics that reports give when the standard deviation is missing (standard error, confidence interval, or median and interquartile range). The tool records them as reported and performs no conversion, so that they must be converted before meta-analysis. Risk-of-bias templates are provided for RoB 2 (33), ROBINS-I (34), QUADAS-3 (35), and QUIPS (36). Risk-of-bias items are excluded from the AI draft, and inserting a template is the only way to add them. Once added, they are pre-extracted like other items, and the plugin suggests a judgment for each domain from the answers, noting when a suggestion rests on AI answers that have not yet been verified. We did not evaluate the extraction of risk-of-bias items. After a pilot extraction on two or three studies, the reviewer revises the form and pilots again. When the protocol is amended, the reviewer approves the differences before the form is drafted again.

## S2.5 LLM Pre-extraction with Verbatim Quotes

Pre-extraction sends one study per request and asks the model to return, for every item, a value together with a verbatim quote that supports it. Multiple documents of the same study are passed together, each labeled with its type (for example, journal article or trial registration), and the items are split by section across several requests only when a request would exceed a token budget. The outcome items of a study always stay in one request. For each item the model returns the value, whether the item is not reported, the verbatim quote, the page and document from which the quote was taken, and a confidence level, in a fixed structure. Elements that do not fit the structure, and items that are not in the extraction form, are discarded and recorded as a partial failure.

The prompt constrains quotes so that they can be checked mechanically. A quote must reproduce the source text, without paraphrase, in at most 300 characters, and must not join separate passages. The last rule was added after the experiment in Section 4.1 of the main text. The confidence level is the model’s own rating of each item as high, medium, or low, and the prompt asks the model to lower it when the documents of a study give different values. The plugin does not check this rating. The input is chosen automatically: the extracted text for PDFs with a text layer, and page images for scanned PDFs without one. The user can also choose to send page images together with the text, an option that is off by default and has not been evaluated. The default model is Gemini 3.8 Flash, and the user can choose another model. Before a run, the extension shows an estimate of the cost, and the user can restrict the run to selected items. Prompts are versioned, and the version used for each extraction is recorded.

## S2.6 Quote Matching and Highlighting

The plugin does not trust the model’s statement of where a value came from. It searches for the returned quote in the text layer of the PDF. Both the quote and the PDF text are first normalized for whitespace, end-of-line hyphenation, ligatures, and full-width and half-width characters, including the whitespace that line breaks introduce in Japanese text. Matching then proceeds in three stages, whose names are used in Table 1 of the main text. In the *exact* stage, the quote must match exactly on or next to the page that the model reported. In the *normalized* stage, it must match exactly anywhere in the document. In the *fuzzy* stage, an approximate match is accepted if the differences amount to no more than 15% of the length of the quote. A quote that none of these stages locates is *failed*. Because the fuzzy stage counts characters, it can accept a quote that differs from the text in a digit, a decimal point, or a sign, and the reviewer has to read the highlighted passage.

Since version 0.12.0, a quote that fails as a whole is tried once more in fragments. The quote is split at line breaks and ellipses, adjacent fragments that appear together in the text are joined again, and each remaining fragment must be at least 8 characters long after normalization. The quote is accepted only if every fragment is located by the stages above, and each fragment is then highlighted separately. This step serves quotes that join a row heading to its data in a table, and it is counted as a match. When a quote matches more than one location, the plugin uses the match nearest to the page that the model reported, and the reviewer can switch to the other candidates. The matched range is drawn over the PDF, in a color that distinguishes verified items, unverified items, items with low confidence, and the item currently selected.

When matching fails, the reviewer still sees the full quote and can search the text or ask the model to locate the quote again. A relocated quote is adopted only if it passes the same matching procedure. Scanned PDFs have no text layer, so quotes cannot be matched. For these documents the plugin highlights the coordinates that the model returns, which cannot be checked mechanically, and therefore always shows the full quote alongside (Appendix S4).

## S2.7 Human Verification

Verification takes place on a single screen, with the PDF on the left and the extraction form on the right (Figure 3 of the main text). Selecting an item jumps to its highlight, and selecting a highlight jumps to its item. When a study has several documents, the viewer switches to the document from which the quote was taken, which also makes it easy to compare a trial registration with the journal article when checking for selective reporting.

The screen is designed so that a reviewer cannot accept the model’s values by default. The reviewer makes one of four decisions on each item: accept, edit, reject and enter a value by hand, or not reported. The decisions have keyboard shortcuts, and the most recent decision can be undone. The form shows the AI value with the status unverified, the human value stays empty until the reviewer decides, and accepting the AI value requires an action. Items for which the model returned no value also count as items to be verified, so that a human decides whether the item is not reported or the model missed it. If unverified items remain, the extension warns the user at export, but it does not prevent the export. We designed these features as countermeasures against automation bias, but we have not measured their effect (Appendix S3.1).

Whether the AI output is good enough to use for a review is decided in advance. Before the pilot, the creator of the review sets acceptance criteria for AI extraction: a minimum accuracy, maximum proportions of false positives, false negatives, and misclassifications, optionally a minimum number of compared cells, the human values to compare against (independent reviewers, consensus, or final values with or without AI assistance), and the levels of the extraction form to include. A false positive is a value that the AI supplies where the human recorded none, or a different value whose quotes cannot be found in the text. A false negative is a value that the human recorded and the AI did not, and a misclassification is a different value whose quote is present in the text. The inputs start from an accuracy of 92% and a false-positive proportion of 3%, adapted from the stopping boundaries that the CESAR project set for data extraction (a sensitivity of 92% and a proportion of major errors of 3%, both as point estimates) (37). In CESAR these are minimum bars below which the evaluation of a tool stops, not targets for passing, and the authors adjust the inputs as needed. The criteria are kept as versions, and a version confirmed after any pilot run has started is recorded as such. After the pilot, the plugin compares the AI values with the human values of the completed pilot studies and reports for each criterion whether it was met, or why it could not be evaluated (no pilot, no compared cells, or too few cells). The help page states that a comparison with values decided while the AI output was visible is not an independent comparison.

Reviewers confirm the arm structure of a study before they verify arm-level items. They can add outcomes that the model did not pick up, and risk-of-bias judgments can differ between results within a study. A dashboard shows, for each study and group of items, the progress of verification, the proportion of AI values that were accepted, the proportion of quotes that failed to match, and the proportion of items not reported. A reviewer who is unsure about a value first decides it and then marks it as needing discussion, with a note. The creator of the review and the adjudicators see the marks of all reviewers in one list, and the marks are carried into the exports and the verification log.

## S2.8 Independent Dual Review and Adjudication

To check whether reviewers who see the model’s output are swayed by it, the plugin supports a second reviewer who works without any AI output. There are three roles: the creator of the review, reviewers, and adjudicators. An account that is not registered in the project sees nothing. A reviewer assigned to work without AI is shown no quotes, no highlights, no AI values, and no AI proposal for the arm structure, and cannot tell whether AI extraction has been run. This reviewer enters the data from the PDF and the definitions in the extraction form alone. Reviewers see only their own verification screen, not the exports or the dashboard. As with the TiAb Review Plugin, this separation holds within the extension only: the values of other reviewers are visible to anyone who opens the spreadsheet directly, so independent extraction also relies on an agreement among reviewers not to do so (38).

For larger teams, the creator of the review can divide the work into review sets. The creator chooses a number of calibration studies, which every reviewer extracts, and a number of groups. The remaining studies are divided at random among the groups, and reviewers are assigned to each group. Reviewers then see only the calibration studies and the studies of their own group, and a group with exactly two reviewers forms the pair whose values are adjudicated and compared. Agreement on the calibration studies can be shown separately for each pair.

Once two reviewers have finished a study, an adjudicator reconciles their values. The adjudication screen first matches the arms that the two reviewers defined and then compares their values item by item. Values on which the reviewers agree are adopted together, and each disagreement is resolved individually to fix the consensus value. The extension reports percent agreement and Cohen’s kappa (39), for each item and over all items. Two values agree when they are identical after surrounding spaces are removed and the options of a multiple-choice answer are put in a fixed order, and two “not reported” answers agree. For kappa, each distinct value is treated as one category, so that for numeric and free-text items kappa corrects the proportion of exact agreement for the distribution of values each reviewer used, and does not measure how close two numbers are. Cells are pooled across studies, without accounting for the clustering of cells within studies. Only studies that both reviewers have finished are counted, a cell that only one reviewer has filled is listed as a disagreement but left out of the statistics, cells left empty by both reviewers are not counted as agreement, and studies in which both reviewers saw the AI output are identified, because their agreement does not measure independent extraction. When more than two reviewers have extracted a study, the adjudicator chooses the pair to compare.

The same environment also measures the AI against the humans. The creator of the review and the adjudicators can compare the current AI values with the human values in two ways: with each independent reviewer, and with the final values, separated into consensus values, values of a reviewer who did not see the AI output, and values of a reviewer who did. For each comparison, the dashboard reports accuracy and the proportions of false positives, false negatives, and misclassifications, defined as for the acceptance criteria, and the failures of quote matching are counted separately. Cells that a human has not yet decided are excluded. The summary and the comparison of each cell can be downloaded. Applied to a completed review, this comparison measures the accuracy of the AI on that review’s own studies, which complements a benchmark on another dataset such as the one in Section 4.2 of the main text.

## S2.9 Export and Reporting

The plugin exports three tables: study characteristics with one row per study, results in long format for meta-analysis, and a verification log. In the log, each row is one decision, accompanied by the AI value and quotes that the reviewer was shown at the time, the source of a consensus value, the version of the extension at the decision, and the version that produced the AI evidence. Items that were never verified also appear as rows, as do the marks for discussion. In the tables of study characteristics and results, an item that no human has decided is left empty. For discussion while verification is under way, the user can choose a draft export that fills such items with the AI value, marks each value as verified, adjudicated, or unverified, and adds a suffix to the file names. The log can be used as supplementary material as it is. A bundle for analysis in R can also be exported, comprising study characteristics, input for meta-analysis, risk of bias, a data dictionary, and every version of the acceptance criteria with its results.

The plugin also drafts the data extraction paragraph of the Methods section. Four variants are available (English or Japanese, for single verification or independent dual verification), written to cover item 9 of PRISMA 2020 (40). The version of the tool, the name of the model, the number of pilot studies, and the acceptance criteria with the result of the pilot are filled in from the project’s records, and what the tool cannot know is left blank for the authors. Together with the verification log, the draft addresses three of the items that the position statement asks authors to report (30): the name and version of the AI tool, the purpose for which and the way in which AI was used, and the steps taken to verify AI-generated outputs, with the outputs themselves available as supplementary material.

## S2.10 Availability and Installation

The SR Data Extraction Plugin is released under the MIT License on GitHub (https://github.com/youkiti/sr-data-extraction-plugin) and distributed through the Chrome Web Store (https://chromewebstore.google.com/detail/sr-data-extraction-plugin/ibpbkgffgkmdmflamhadbcfjgfljjgip), where version 0.1.0 was published on 12 July 2026. Each release is archived on Zenodo (concept DOI 10.5281/zenodo.24488766), and the version described here has the DOI 10.5281/zenodo.24488767. A user guide with videos is available, and the interface is provided in Japanese and English. The requirements are Google Chrome, a Google account, and an API key for an LLM. Gemini offers a free tier, but under its terms Google may use the content submitted on the free tier to improve its products and machine learning technologies, human reviewers may read it, and users are asked not to submit sensitive, confidential, or personal information. Content submitted on the paid tier is not used to improve Google’s products. The terms also allow only the paid tier when an application built on the API is made available to users in the European Economic Area, Switzerland, or the United Kingdom (41). Review teams should therefore check whether sending the full text of their papers, or unpublished data, to a free tier is compatible with the licences of the papers and the rules of their institutions. This paper describes version 0.36.2, whose extraction prompt (version 17) was used in the evaluations of Section 4.2 of the main text and Appendix S5.

Changes between versions are documented publicly. A changelog in the repository lists, for each version, every change that can alter AI output or the way it is counted, including the default model, the versions of the prompts, default settings such as the reasoning effort, and the methods of quote matching and agreement statistics. The release procedure stops if such a change has been made without an entry. Each AI call records the version of its prompt, so that a value can be traced to the prompt that produced it. Known errors that affected values, decisions, aggregates, exports, or the Methods text are published with the versions they affected, a way of checking for them in the project spreadsheet, and the remedy. The repository also provides citation metadata in the Citation File Format, updated with each release, so that authors can cite the version they used.

# Appendix S3. Main Evaluation: Methods in Detail

**Data.** We built the main evaluation from Cochrane-bench, a benchmark derived from Cochrane reviews whose full text is open access in PubMed Central (42–44). For each review, the gold standard is the set of numbers that the review authors entered for each included study in the data package of their meta-analyses. The reports of the included studies are those available as open access in PubMed Central. We used the arm-level numbers of dichotomous outcomes (events and number of participants per arm) and continuous outcomes (mean, standard deviation, and number of participants per arm), from 17 reviews licensed CC BY (2 reviews), CC BY-NC (12 reviews), or CC BY-NC-ND (3 reviews). Of 144 studies with such data, 6 had no report available as PDF and were excluded, leaving 138 studies, 1,073 benchmark items (one analysis of one study), and 5,080 values. Diagnostic accuracy tables and generic inverse-variance data were not included.

**Reference labels.** A value entered by review authors need not appear in the open-access reports: it may come from a supplement, a trial registry, or the investigators, or it may have been converted or corrected by the review authors. Each value therefore carries a reference label that states what the reports say: reported (the reports state the value), derivable (it follows by simple arithmetic from values the reports state), different value (the reports state the same quantity with a different value), or not in the documents. Two LLM readers (Claude Opus 5.5 and GPT-6 Astra with high reasoning effort), each with access only to the reports of the study, labeled every value independently, and every label other than not in the documents had to be supported by a quote that contained the value. The readers were also given the figure images of the reports, and a number printed only in a figure counted as reported. A quote taken from the report text had to be found verbatim in that text. A quote copied from a figure could not be checked mechanically, so a label that rested on a figure was kept only when both readers agreed on it or the adjudicator confirmed it. Of the 2,325 values finally labeled reported, 253 had been found by the readers only in figures. One author (Y.K.) adjudicated the disagreements and reviewed a sample of agreed labels. For the CC BY-NC tier (the 15 reviews licensed CC BY-NC or CC BY-NC-ND, which Cochrane-bench distributes separately from the 2 reviews licensed CC BY), part of this adjudication was delegated to a third LLM (Claude Fable 5.2), whose decisions were accepted only when it was certain and its quote passed the same mechanical check, and agreed labels of two kinds in the sample (both readers derivable, or both not in the documents) were accepted without review (Appendix S3.1). When some reports of a study were not available as PDF, the values whose supporting report had been left out were labeled again from the reports given to the model (93 values). The final labels were 2,325 reported, 247 derivable, 112 different value, and 2,396 not in the documents. The plugin’s output was not shown at any stage of labeling.

**Procedure.** Each study was sent to the model in one request containing all of its items. The plugin’s production prompt (version 17) was used, with the text layer of each PDF extracted with the same library as the extension, and the review’s own statements on the time points to use. Each item was given the name of the analysis, the outcome, the names of the two arms, the data type, and the footnotes that the review authors attached to the row. The gold values and the reference labels were not given. The names of the arms and the footnotes come from the completed review and would not be available to a review team before extraction. The generation settings were those of production: temperature 0 for Gemini (Anthropic’s current models do not accept a temperature), the default reasoning effort, which is low for both models, and the output format that the released plugin requires. The plugin also sends all outcome items of a study in one request, so the benchmark did not differ from production in this respect. We ran Gemini 3.8 Flash, the default model, and Claude Haiku 5.5 once each. The evaluation plan also registered Claude Sonnet 5.5, but in the smoke test it returned far fewer values than the other two models (28 of 104), and we decided not to run it (Appendices S3.1 and S3.2).

**Metrics.** The primary metric was sensitivity, following the definition of the CESAR protocol (“the proportion of available data items that were correctly extracted”) (37): among values labeled reported, the proportion for which the model returned the gold value. We calculated it for each review and averaged it over the 14 reviews that had at least one value labeled reported, so that reviews with many studies did not dominate. The other 3 reviews had no value labeled reported. A match was a string match after normalization, or a numeric match that ignored notation (trailing zeros, digit grouping, and the form of the minus sign), without unit conversion or rounding. The 95% interval came from a two-stage bootstrap that resampled reviews and then studies within reviews (2,000 replicates), and reflects the sampling of studies only, not variation between runs of a model. Secondary metrics included the same sensitivity pooled over all values, the proportions of reported values that the model answered with a wrong value, marked as not reported, or did not return at all, the proportion of values not in the documents for which the model returned a number, matching success with fragments counted as in production (Appendix S2.6), the accuracy over reported values and values not in the documents (a value not in the documents counted as correct when the model marked it as not reported), and the API cost per study, calculated from the token counts.

## S3.1 Threats to Validity in Detail

The main evaluation covers 17 Cochrane reviews in several clinical areas, but only reviews and study reports that are open access, only arm-level numbers of dichotomous and continuous outcomes, and only reports available as PDF with a text layer. The models read the text layer only, whereas values that appear only in figures were labeled reported, which was expected to lower the sensitivity that a tool reading text can reach. Of the 253 such values, however, 186 also appeared in the text layer, including all those that the models matched (Appendix S3.2). The reference labels were produced by LLM readers whose labels had to be supported by quotes, which could be checked mechanically for text but not for figures, with adjudication by one author rather than by two independent people. In the CC BY-NC tier, part of the adjudication was delegated to a third LLM under mechanical checks, and two kinds of agreed labels in the review sample were accepted without review. These were deviations from the evaluation plan, decided before scoring and recorded in the plan (45). In samples of agreed labels, the adjudicating author changed 9 of 180 labels (5.0%) in the CC BY tier and 4 of the 78 labels that the author reviewed (5.1%) in the CC BY-NC tier, 9 of the 13 changes from different value to derivable. The CC BY sample was reviewed in an earlier labeling round, before figure images were added to the inputs, and was not drawn again. Errors in the reference labels remain possible. Because each model was run once, the intervals reflect the sampling of studies and not variation between runs. Claude Sonnet 5.5, registered in the plan, was not run after the smoke test, and the planned comparison covers two models only. GPT-6.2 Sol was added after these two had been scored, with its reasoning effort chosen on a pilot of 10 of the same studies. The benchmark, like the plugin, requests all outcome items of a study in one call, and omissions rose with the number of values requested (Appendix S3.2).

Beyond the samples above, the reference labels were not checked independently, and we did not analyze how errors in them would change the sensitivity. During development, the default model, the order of the prompt, and an instruction on completeness were chosen on a separate dataset of 10 insomnia trials with a human gold standard from our earlier study (12). We do not report those results, because that dataset was used to tune the plugin and cannot be made public, but the prompt evaluated here was therefore not developed independently of all data. The extraction prompt advanced from version 1 (3 July 2026) to version 17 (16 November 2026) as functions were added and errors corrected, for example extraction per study, scanned PDFs, several quotes per item, and lists of outcomes, and the public changelog lists each version. Within a review, what the user adapts is the extraction form, not the prompt: the form is drafted from the protocol and one to three sample papers, revised after a pilot on two or three studies, and then applied to the remaining studies (Section 3.1 of the main text). The pilot studies thus serve as development data for that review, and the results on them do not estimate performance on the remaining studies. Costs were calculated from the token counts in the API responses and the published prices, not from invoices. Evaluations of LLMs for data extraction share further pitfalls that also apply here (14).

More importantly, we evaluated the output of the models, not the data that a review team would obtain after verification. We did not measure the accuracy of the final data after human verification or the time that verification takes with and without AI. Both have been measured prospectively for a similar workflow with another tool (accuracy 91.0% versus 89.0%, and a median of 41 minutes saved per study) (15), but not for this plugin. Nor did we measure whether matched quotes actually support the extracted values, the effect of the countermeasures against automation bias, agreement between reviewers in real projects, usability, or performance on papers in languages other than English. We found no experiment that compared countermeasures against automation bias in AI-assisted data extraction. A load test that wrote about 40,000 rows was run in a local test environment, not against the Google Sheets API. It found an error in writing large batches, which was corrected, but the behavior of the real API under quotas, concurrent editing, and interrupted connections was not tested at that scale.

## S3.2 Further Results of the Main Evaluation

These results come from the same scoring as Table 2 of the main text and were not part of the evaluation plan. Excluding the 253 reported values that the readers found only in figures, and 18 reported values without a recorded source, the mean sensitivity over reviews for the remaining 2,054 values was 59.6% for Gemini 3.8 Flash, 38.6% for Claude Haiku 5.5, and 50.6% for GPT-6.2 Sol (63.2%, 33.3%, and 69.4% pooled over values). Of the reported values returned with a wrong value or with more than one value for the same item (183, 144, and 242), the value matched the gold value of the other arm for the same item in 4, 16, and 4, the gold value of another item of the same arm in 14, 10, and 8, and more than one value was returned for 8, 29, and 84. The remaining 157, 89, and 146 matched no other gold value of the study. Rules for a standard error given as a standard deviation, a factor of a power of ten, rounding, and a percentage given as a count explained 2, 2, and 1 of these.

The label of a value found only in figures is not reliable. Of the 253 values that the readers found only in figures, 186 also appeared as a number in the text layer of the PDF, 43 more were the sum or difference of other gold values of the same study, and 24 were neither. All the values among the 253 that the models matched (94, 45, and 74) appeared in the text layer. In five of these that we read, four numbers stood in tables of the report and one, a sample size of 6, matched another number in the text. The exclusion above therefore does not isolate the values that a tool reading text cannot reach.

Omissions rose with the number of values requested in a study (median 24, interquartile range 12 to 42, range 4 to 348). Of the values requested from studies with 4 to 12, 14 to 24, 28 to 42, and 44 to 348 values, Gemini 3.8 Flash did not return 1.5%, 1.7%, 21.9%, and 64.6%, and Claude Haiku 5.5 10.7%, 26.2%, 50.6%, and 69.9%. Gemini 3.8 Flash returned every value in 100 of the 138 studies and Claude Haiku 5.5 in 73. No response came within 90% of the limit on output tokens, and no request failed for reaching it. Claude Haiku 5.5 returned 24 elements that did not fit the response structure, all in one study. GPT-6.2 Sol, run through the Codex command-line interface, returned every value in all 138 studies. In the smoke test on 4 studies, Claude Sonnet 5.5 returned 28 of the 104 requested values, against 104 for Gemini 3.8 Flash and 100 for Claude Haiku 5.5.

Excluding the 10 studies used to choose the reasoning effort of GPT-6.2 Sol, the mean sensitivity over reviews in the remaining 128 studies was 61.9% (95% bootstrap interval 42.6% to 78.6%) for Gemini 3.8 Flash, 38.6% (21.8% to 56.3%) for Claude Haiku 5.5, and 51.3% (32.1% to 66.7%) for GPT-6.2 Sol. Footnotes of the review authors that contained a number were attached to 64 of the 1,073 benchmark items (290 values, 64 of them labeled reported).

# Appendix S4. Coordinate Highlighting for Scanned PDFs: Proof of Concept

For scanned PDFs, which have no text layer, we tested whether the model can return the coordinates of the supporting passage. We used one scanned paper and eight items, four of them table cells. Each page was rendered as an image at twice the nominal page size and sent in one request to Gemini 3.5 Flash at temperature 0, which returned a value, a quote, and a box for each item. We drew the boxes on the page images and judged a box usable if it contained the target value, even when its edge cut a few characters or extended past the target, and misplaced if it did not contain the target. The boxes were inspected by an LLM agent during development and checked again by a second model, not by an independent human assessor. When the model was not told the values, it read all eight values correctly, and seven of the eight boxes were usable. One was clearly misplaced. When the values were given in the prompt, a task of locating a known answer rather than of extraction, all eight boxes were usable. A box can thus be misplaced even when the value is correct, and the correctness of the value and the precision of the location have to be evaluated separately. On a rotated page, the model’s localization was shifted in the single case we tried. This is a proof of concept on one paper, not an estimate of performance.

# Appendix S5. Additional Analyses Outside the Evaluation Plan in Detail

Three further analyses were not part of the evaluation as first planned, and we report them as exploratory. The first two place the sensitivity of the main evaluation beside results on other benchmarks, and the third tests whether smaller requests reduce the values not returned (Section 4.4 of the main text).

First, we ran the plugin’s production prompt (version 17) on the test set of an open benchmark of RCTs (46): 110 trials with 656 comparisons, 171 of binary and 485 of continuous outcomes. We used two inputs: the Markdown texts of the abstract and results sections that the benchmark distributes, which the earlier models were given, and the text layer of the PDFs, which were available for 105 trials. Each trial was sent in one request. Gemini 3.8 Flash and Claude Haiku 5.5 ran with the generation settings of Section 4.2 of the main text, and GPT-6.2 Sol ran through the Codex command-line interface with medium reasoning effort, once each. The data, the metric, and the published values for comparison were added to the evaluation plan (version 1.6) before any model was called on these data (45). The metric was that of the benchmark, the proportion of comparisons for which all values were extracted correctly, calculated with the benchmark’s own scoring script, which reproduced the published values for GPT-4. From the Markdown texts, Gemini 3.8 Flash extracted all values of a comparison correctly for 69.0% of binary and 51.3% of continuous outcomes, GPT-6.2 Sol for 50.9% and 44.7%, and Claude Haiku 5.5 for 41.5% and 27.2%. From the text layer of the PDFs of 105 trials, the values were 68.9% and 41.2%, 56.7% and 37.6%, and 36.6% and 22.5%. The published values for GPT-4 were 65.5% and 48.7% (46). Because the PDFs covered 105 of the 110 trials, the two inputs differ in the set of trials as well as in the format.

Second, on the full Cochrane-bench, the source of our gold standard (42,43), Claude Haiku 5.5 was run outside the plugin, with each study handled in a fresh model conversation that was given text built from the JATS XML of the reports and their figure images. It reached a field accuracy of 84.2% in the CC BY tier (884 of 1,050 values, 42 studies) and 64.9% in the CC BY-NC tier (6,231 of 9,608 values, 300 studies). Three reviews in the CC BY-NC tier of Cochrane-bench (8 studies, 196 values) are licensed CC BY-NC-ND and are not in the two licensed records. Without them, the field accuracy in the CC BY-NC tier was 64.6% (6,080 of 9,412 values, 292 studies). That benchmark also covers diagnostic 2x2 tables and generic inverse variance data. Its field accuracy counts a value as correct when it equals the gold value, or the number in the report where the review authors used a different one, and counts a value that is not in the documents as correct when it is left empty. It is therefore not comparable with the sensitivity in Table 2 of the main text.

Third, we sent the outcome items in smaller requests. The analysis was defined after the results of the main evaluation were known, its conditions (studies, request size, prompt version, and a cost limit) were recorded in the evaluation plan (section 15) before the runs, and no criterion for judging the results was set (45). The 30 studies with 44 or more requested values (all labels) came from 9 reviews, 6 of which had values labeled reported, and had 640 items and 2,936 values (938 reported, 94 derivable, 56 different value, and 1,848 not in the documents). All conditions used prompt version 18, which followed version 17 of the main evaluation. In the smaller requests, each request carried at most two outcomes (at most 12 values), giving 330 requests per model, and the full text of the reports was sent with each request. The comparison with one request per study used three runs of Gemini 3.8 Flash on all 138 studies with prompt version 18, rescored on the 30 studies without new model calls, and we report the mean of the three runs. Gemini 3.8 Flash and Gemini 4 Hydrogen were run once with smaller requests through the Gemini API, one request at a time. Hydrogen ran with the model’s default reasoning, because the production path sends a reasoning setting only to Gemini 3 models, and was not run with one request per study, so its results cannot separate the model from the request size. Qwen4-35B-A3B (the official FP8 weights) was added later to the plan (section 15.6), before its runs, and was run once with each request size on a local server (vLLM, context length 262,144 tokens) through an OpenAI-compatible interface, with the server’s default settings and no temperature sent. It ran two requests at a time on a server shared with other tasks, so its response times are not comparable with those of the Gemini models. No request failed in any condition. The 95% intervals come from the two-stage bootstrap of the main evaluation (2,000 replicates) within the 30 studies and are wide, because only 6 reviews had values labeled reported. Because the studies and the prompt version differ, these results should not be set beside Table 2 of the main text.

Table S1. Smaller requests in the 30 studies with 44 or more requested values (938 values labeled reported, 1,848 not in the documents).

| Metric | Gemini 3.8 Flash, one request per study (mean of 3 runs) | Gemini 3.8 Flash, smaller requests | Gemini 4 Hydrogen, smaller requests | Qwen4-35B-A3B, one request per study | Qwen4-35B-A3B, smaller requests |
| --- | ---: | ---: | ---: | ---: | ---: |
| Sensitivity, mean of reviews (95% bootstrap interval) | 50.2% (range of runs 48.0% to 52.9%) | 76.4% (41.2% to 88.9%) | 80.3% (43.2% to 95.4%) | 54.0% (21.7% to 73.9%) | 74.8% (40.8% to 87.6%) |
| Sensitivity, pooled over values | 36.7% | 78.4% | 77.1% | 35.5% | 73.3% |
| Values labeled reported: not returned | 55.3% | 0.4% | 1.7% | 57.1% | 6.5% |
| Values labeled reported: marked as not reported by the model | 4.2% | 14.3% | 15.6% | 4.1% | 10.0% |
| Values labeled reported: wrong value returned | 3.7% | 6.9% | 5.7% | 3.3% | 10.1% |
| Values labeled not in the documents: number returned | 4.4% | 11.1% | 8.1% | 5.0% | 16.4% |
| Matching success of quotes | 97.0% | 98.5% | 100% | 100% | 100% |
| API cost, USD per study, discounted price | 0.035 | 0.201 | 0.943 | none (local) | none (local) |
| API cost, USD per study, list price | 0.071 | 0.427 | 0.943 | none (local) | none (local) |
| Output tokens per study, including reasoning | 5,084 | 14,268 | 81,945 | 15,017 | 47,764 |
| Median response time per study, all | 24.9 s | 88.2 s | 249.5 s | 477.4 s | 1,236.0 s |

| Metric | Gemini 3.8 Flash, one request per study (mean of 3 runs) | Gemini 3.8 Flash, smaller requests | Gemini 4 Hydrogen, smaller requests | Qwen4-35B-A3B, one request per study | Qwen4-35B-A3B, smaller requests |
|---|---:|---:|---:|---:|---:|
| requests summed | | | | | |

The 95% bootstrap intervals of the three runs with one request per study were 20.2% to 67.8%, 22.1% to 71.3%, and 18.5% to 66.3%. The discounted price of Gemini 3.8 Flash is valid until 31 December 2026, and Gemini 4 Hydrogen has one price. The cost of Qwen4-35B-A3B excludes electricity. Its response times were measured with two requests at a time on a shared server.

Table S2. Values labeled reported that did not match the gold value, by type of error (counts, with the mean of 3 runs for one request per study with Gemini 3.8 Flash).

| Type of error | Gemini 3.8 Flash, one request per study | Gemini 3.8 Flash, smaller requests | Gemini 4 Hydrogen, smaller requests | Qwen4-35B-A3B, one request per study | Qwen4-35B-A3B, smaller requests |
|---|---:|---:|---:|---:|---:|
| No value returned | 519.0 | 4 | 16 | 536 | 61 |
| Marked as not reported | 39.3 | 134 | 146 | 38 | 94 |
| Equal to the gold value of the other arm | 1.0 | 0 | 0 | 0 | 1 |
| Equal to the gold value of another item of the same study | 3.0 | 6 | 2 | 0 | 5 |
| Other, one different value | 27.0 | 45 | 7 | 17 | 56 |
| Other, several different values | 4.0 | 14 | 44 | 14 | 33 |

With smaller requests, the same documents are sent once per request, so the cost and the response time rose with the number of requests. In the runs of Gemini 3.8 Flash, 8.5% of the input tokens were served from the provider’s prompt cache. If every request after the first one for a study had been served from the cache up to the end of the full text, the cost of the smaller requests would have been about USD 0.084 per study for Gemini 3.8 Flash and USD 0.663 for Gemini 4 Hydrogen, whose cost was mostly output. This estimate assumes a cache hit that implicit caching does not guarantee and excludes the storage fee of explicit caching.

# Appendix S6. Check Against the Responsible Handover Questions of RAISE 3

We checked the extension against the Responsible Handover items of the RAISE 3 Responsible Handover tool (draft version 4.0) (31) and recorded each finding in a public issue of the plugin repository (https://github.com/youkiti/sr-data-extraction-plugin/issues/381). The table below reproduces that record so that it does not depend on the issue page. “Finding before correction” is the judgment at the first audit, and “Correction” lists the plugin pull requests (PRs) that addressed it.

| Area | What was checked | Finding before correction | Correction |
| --- | --- | --- | --- |
| Intended use and role of the tool | Whether the help and README state what the tool is for, when not to use it, whether it supplements or replaces human work, and how much human involvement is expected. Whether the stated role matches the RAISE 3 recommendation for each task | Partly met. The README and FAQ said “AI pre-extraction plus human verification” but had no intended-use section and no statement on supplementing rather than replacing humans or on situations to avoid | Intended-use section and RAISE 3 positioning added to the help (plugin PR #389) |
| AI pre-extraction: quote verification | Whether each verbatim quote is mechanically matched to the PDF text, whether missing or fabricated quotes are visible to the user, and whether fabricated, wrong, and missing values can be compared with human extraction | Partly met. Quotes were matched for text PDFs, but scanned PDFs were not checked, a failed match could be accepted in one click, the failure badge was untranslated, and no comparison with human extraction existed | Warning before accepting unverified quotes, clearer badges, and handling of scanned PDFs (plugin PRs #391, #446). AI-versus-human comparison added (plugin PR #446) |
| Paper chat and AI-drafted extraction schema | Whether chat answers can enter the extraction results directly, whether the chat is labeled exploratory, and whether an AI-drafted schema must be confirmed by a human before use | Met for both in function. The chat had no write path to results and the schema draft was saved only after human confirmation. Partly met in wording because the chat notice did not say “exploratory” | Exploratory-use wording added to the chat notice and help (plugin PRs #389, #453). None needed for the schema flow |
| Risk-of-bias templates | Whether human confirmation is required for AI-generated risk-of-bias judgments and whether the help explains verification within the review | Partly met. Human accept, edit, or reject was required and unconfirmed items were badged, but algorithmic suggestions were computed from unconfirmed AI answers without saying so, and the help had no verification guidance | Verification guidance added (plugin PR #389). A notice under the suggestion when it rests on unconfirmed AI answers (plugin PR #453) |
| Independent double review and adjudication | Whether an AI result can be counted as a reviewer or can finalize a value without a human, and whether adjudication records show who decided | Met. AI rows were not counted as reviewers and were not used for final values. Partly met for provenance because the adjudication record did not show which source value was chosen | Bulk-match adoption recorded as a separate source and human-only counting kept (plugin PRs #391, #448). The adjudication record shows which source value was chosen and whether it came from accepting an AI value (plugin PR #448) |
| Logging of AI calls | Whether full prompts, prompt versions, model IDs, generation settings, operator, and retries are recorded for each run, and whether a prompt change forces a version change | Not met for generation settings and partly met overall. Reasoning effort was not passed in extraction, settings were not recorded, retry and re-location records could be | Reasoning effort passed and settings recorded from the request actually sent, retry and recovery paths aligned, and prompt-text fingerprints fixed in tests (plugin PRs #388, |

| Area | What was checked | Finding before correction | Correction |
| --- | --- | --- | --- |
| | | mislabeled, a failed log upload could lose the record, and no check caught an unbumped prompt version. Model aliases were not used | #439, #444). Later features added to the fingerprint tests and full-prompt logging (plugin PR #453). The generation settings actually sent, the model version returned by the API, and the operator are recorded for each call (plugin PR #439) |
| Outputs for manuscripts and exports | Whether the generated Methods text and exported reports match what was actually done and recorded | Not met. The Methods text claimed all items were pre-extracted, named the wrong model for schema drafting, described steps that had not occurred, and described independent verification inaccurately. The tool version was the current one rather than the one used | Conditional Methods text built from the actual records (plugin PRs #390, #394, #439, #451). The help and screen now state that the text is an example to be checked |
| Human oversight | Whether any path lets AI output become final without a human, whether humans can override, whether an audit trail exists, and whether unread bulk results are counted as human judgments | Partly met. No AI-only path existed and decisions were logged, but failed quote matches could be accepted without warning, and cells empty on both sides were counted as agreement | Warning before accepting unverified values and no agreement counted for empty cells (plugin PRs #391, #444, #448) |
| Validation within the review | Whether AI output can be compared with human results, whether acceptance criteria can be set in advance and reported, and whether non-comparable states are shown as “0 compared” | Partly met for comparison and Not met for pre-specified criteria and non-comparable states. No tool separated fabricated, wrong, and missing values, no place stored acceptance criteria, and several screens showed zero counts when nothing had been compared | “Not comparable” displays (plugin PRs #391, #446), AI-versus-human comparison (plugin PR #446), and storage and reporting of pre-specified criteria (plugin PR #451) |
| User-changeable settings and risk | Whether the documented default matches the setting at which performance was measured and whether the risk of changing settings is explained | Not met. The help said the default model was chosen by benchmark, but the benchmark predated a change to the default reasoning effort and performance at the current default was unmeasured. The reasoning-effort note did not mention lower accuracy | Help rewritten to state that performance at the current default is unmeasured and to explain the accuracy risk of lower reasoning effort (plugin PR #389). Performance at the default settings was later measured in the main evaluation (Section 4.2 of the main text) |
| Data destinations, handling, and copyright | Whether manifest permissions, actual network destinations, privacy policy, help, and landing page agree, whether what is sent and each provider’s data handling are stated, whether API key storage is described accurately, and whether copyright cautions for PDFs appear | Not met. Store declarations omitted a provider, the policy omitted page images, protocol text, collaborator email addresses, and the picker page, provider data handling (including the Gemini free tier) was absent, the landing page overstated key privacy, and copyright cautions were partial | Policy, help, and store documents corrected, the unneeded tabs permission removed, key storage described, and a copyright notice added to the import screen (plugin PRs #389, #392, #441). Gemini free-tier wording aligned with the provider terms (plugin PR #443). The disclosure of data sent for option suggestions was added later (plugin PR #453) |
| Terms, rights, funding, conflicts of interest, limitations, change log, and environmental impact | Whether the terms agree with the software license, whether the developer disclaims rights over imported content and training use, whether funding, conflicts of interest, evaluation limits, and environmental impact are documented, and whether a public change log exists | Terms and license: Met. Rights and training use: Partly met. Funding: Partly met (absent from the help). Conflicts of interest: Not met (no statement anywhere). Evaluation limits, change log, and environmental impact: Not met | Terms and license: None needed. Rights, funding and conflicts of interest, evaluation limits, and one sentence on environmental impact added (plugin PR #389). Public change log and a rule for recording AI-relevant changes added (plugin PRs #437, #438) |
| Chrome Web Store declarations and listing | Whether the privacy declarations and listing text | Partly met. No copy of the declarations existed in the | Declaration and listing drafts corrected (plugin PRs #389, |

| Area | What was checked | Finding before correction | Correction |
|---|---|---|---|
| | match actual behavior and the privacy policy | repository and the listing and declaration drafts had inaccuracies | #453). The developer then updated the declarations and listing text in the store dashboard by hand |
| Disclosure and consent before data is sent | Whether prominent disclosure and consent appear in the interface before data goes to an AI service or a Google account is used | Partly met. Only a passive notice on the import screen existed and no consent screen was present | Consent screen before the first AI use and before first sign-in, versioned so that it is shown again when practices change (plugin PRs #392, #443, #445). Checked against the store policy text and tested in a live profile (plugin PR #449) |
| Cost | Whether a pre-run estimate and a post-run cost display exist and whether free and paid tiers are explained correctly | Partly met. A pre-run estimate existed and post-run cost was shown to the owner only, with no explanation that estimates use paid prices on the free tier | Cost and free-tier explanations added (plugin PR #389) |